\documentclass{article}
\usepackage{amsmath,amssymb,amsthm,mathtools}
\usepackage{bm}
\usepackage[backref=page,colorlinks=true,citecolor=blue]{hyperref}
\renewcommand*{\backrefalt}[4]{%
  \ifcase#1\or (Cited on p. #2.)\else (Cited on pp. #2.)\fi}
\newcommand{\F}{\mathbb F}
\newcommand{\Rk}{\operatorname{Rank}}
\DeclareMathOperator{\wt}{wt}

\newcommand{\poly}{\operatorname{poly}}
\newcommand{\restr}{\mathcal R}
\newcommand{\azero}{\alpha_0}
\newcommand{\proofpart}[1]{\par\medskip\noindent\textsc{#1.}}
\DeclareMathOperator{\tr}{tr}
\newtheorem{theorem}{Theorem}[section]
\newtheorem{lemma}[theorem]{Lemma}

\theoremstyle{remark}

\usepackage{thm-restate}
\newcommand{\mainranktitlesuffix}{}
\hypersetup{pdftitle={Optimal Bilinear Complexity for Thin Rectangular Matrix Multiplication},
 pdfauthor={Keewoo Lee}}
\title{Optimal Bilinear Complexity for Thin Rectangular Matrix Multiplication}
\author{Keewoo Lee\\
Ethereum Foundation\\
{\hypersetup{urlcolor=black}\href{mailto:keewoo.lee@ethereum.org}{\nolinkurl{keewoo.lee@ethereum.org}}}}
\date{}
\begin{document}
\maketitle
\begin{abstract}
We prove that multiplying an $N\times N$ matrix by an $N\times\lfloor N^\alpha\rfloor$ matrix has bilinear rank $\Theta_\alpha(N^2)$ over any field, for any fixed $0\le\alpha<\alpha_0=2/(5\log 5)\approx 0.172$. At the endpoint $\alpha=\alpha_0$, Coppersmith's 1982 algorithm gives an $O(N^2\log^2 N)$ rank bound over fields with at least $N$ elements. For each fixed exponent below this endpoint, we remove the $\log^2 N$ factor and the field-size restriction, matching the $N^2$ lower bound, up to a constant factor depending only on $\alpha$.
\end{abstract}

\section{Introduction}

In algebraic complexity theory, a bilinear algorithm for matrix
multiplication first forms linear combinations of the entries of each
matrix separately. It multiplies pairs of these combinations, one from
each matrix, and recovers every output entry as a linear combination of
the resulting products. The minimum number of products needed is called the
\emph{bilinear rank}, or simply the \emph{rank}.
For instance, multiplying an $N\times N$ matrix by a
single column vector has rank exactly $N^2$ over any field.
Coppersmith \cite{DBLP:journals/siamcomp/Coppersmith82} showed that over fields with at
least $N$ elements, replacing this vector by a matrix with
$\lfloor N^{\alpha_0}\rfloor$ columns increases the rank by only a
factor of $O(\log^2 N)$, where $\alpha_0=2/(5\log 5)\approx 0.172$.
That is, multiplying an $N\times N$ matrix by an
$N\times\lfloor N^{\alpha_0}\rfloor$ matrix has rank
$O(N^2\log^2 N)$ over fields with at least $N$ elements.

Subsequent research focused on increasing the width $\lfloor N^\alpha\rfloor$
attainable with rank $O(N^{2+\varepsilon})$ for every $\varepsilon>0$.
For a fixed field, the supremum of these values of $\alpha$ is called the
\emph{dual matrix multiplication exponent}.
Successive lower bounds were approximately
$0.295$ (Coppersmith \cite{DBLP:journals/jc/Coppersmith97}), $0.303$
(Le Gall \cite{DBLP:conf/focs/Gall12}), $0.314$ (Le Gall and Urrutia \cite{DBLP:conf/soda/GallU18}), and
$0.321$ (Vassilevska Williams, Xu, Xu, and Zhou \cite{DBLP:conf/soda/WilliamsXXZ24}).
A series of results in 2026 established that the dual exponent is $1/2$
over every field.
In characteristic zero, OpenAI obtained a lower bound above
$0.465$ \cite{OAI:Complex-Matrix-Multiplication-Below-2.258-and-Rectangular-Bounds-September-24-2026} and Uzna\'nski reached $1/2$ \cite{DBLP:journals/corr/abs-2610-10494}.
Amanov, van den Berg, and Zuiddam obtained $1/2$ over every field \cite{DBLP:journals/corr/abs-2610-30054}.
Vassilevska Williams derived the matching upper bound on the dual
exponent \cite[Corollary~2]{vw26} using OpenAI's lower-bound
argument for square matrix multiplication \cite{OAI:The-matrix-multiplication-exponent-is-nine-fourths-November-24-2026}.

However, exponent bounds ignore factors of $N^{o(1)}$, so they leave finer
questions about rank unanswered. For a given width, how close can we get to
the $N^2$ lower bound?\footnote{Coppersmith \cite{DBLP:journals/siamcomp/Coppersmith82}
suggested that a finer analysis might give a rank bound of
$O(N^2(\log N)^{3/2})$.} In particular, how many columns can the second
matrix have while the rank remains $O(N^2)$? To our knowledge, the best
prior bounds on this width come from a construction of Brockett and
Dobkin \cite{DBLP:journals/siamcomp/BrockettD76}. Over fields of
characteristic other than two, their construction achieves rank
$N^2+o(N^2)$ whenever the second matrix has $N^{o(1)}$ columns.

\paragraph{Our Contribution.}
In this work, we show that multiplying an $N\times N$ matrix by an
$N\times\lfloor N^\alpha\rfloor$ matrix has rank $\Theta_\alpha(N^2)$
over any field $\F$, for every fixed $0\le\alpha<\alpha_0\approx 0.172$.
We obtain this bound by building on Coppersmith's
construction \cite{DBLP:journals/siamcomp/Coppersmith82} and eliminating both
sources of its $\log^2 N$ overhead for every fixed exponent below the
endpoint $\alpha_0$. Compared with the construction of Brockett
and Dobkin \cite{DBLP:journals/siamcomp/BrockettD76}, our result extends
optimal quadratic rank from $N^{o(1)}$ columns to $\lfloor N^\alpha\rfloor$
columns.

More precisely, we show the following, where $\Rk_\F(\langle I,J,K\rangle)$
denotes the rank of multiplying an $I\times J$ matrix by a $J\times K$
matrix over $\F$.

\begin{restatable}[Main Theorem\mainranktitlesuffix]{theorem}{mainranktheorem}\label{thm:main}
Fix $0\le\alpha<\azero=2/(5\log 5)$. There is a constant $C_\alpha$
such that, for every field $\F$ and every positive integer $N$,
\[
 N^2\le\Rk_\F(\langle N,N,\lfloor N^\alpha\rfloor\rangle)\le C_\alpha N^2.
\]

Furthermore, a bilinear formula achieving this upper bound can be
constructed deterministically over the prime subfield from the matrix
dimensions and $p=\operatorname{char}(\F)$ in
$\poly_\alpha(N,\log(2+p))$ bit operations.
\end{restatable}

The accompanying Lean formalization is available at
\url{https://github.com/keewoolee/thin-matmul-lean}.

\paragraph{Organization.}
In Section~\ref{sec:schonhage}, we review Sch\"onhage's identity
\cite{DBLP:journals/siamcomp/Schonhage81},
the starting point for both Coppersmith's algorithm and ours.
In Section~\ref{sec:coppersmith}, we review Coppersmith's
construction \cite{DBLP:journals/siamcomp/Coppersmith82},
highlighting the steps that contribute a logarithmic factor or require a
large field.
In Section~\ref{sec:our-algorithm}, we modify these steps to remove both
logarithmic factors and the field-size restriction.

\section{Preliminaries}
\label{sec:preliminaries}

For each positive integer $n$, write $[n]=\{0,\ldots,n-1\}$.
For a vector $\bm{u}$, $\wt(\bm{u})$ denotes its Hamming weight,
the number of its nonzero coordinates.

\paragraph{Matrix Multiplication and Bilinear Rank.}
For matrices $\bm{A}=(a_{ij})$, $\bm{B}=(b_{jk})$, and $\bm{C}=(c_{ki})$ of
indeterminates with sizes $I\times J$, $J\times K$, and $K\times I$, the
\emph{matrix multiplication tensor} is the trilinear form
\[
 \langle I,J,K\rangle=\tr(\bm{A}\bm{B}\bm{C})
 =\sum_{i\in[I]}\sum_{j\in[J]}\sum_{k\in[K]}a_{ij}b_{jk}c_{ki}.
\]
The coefficient of $c_{ki}$ is the output entry $(\bm{A}\bm{B})_{ik}$.
Consider a decomposition into $R$ rank-one terms
\[
 \langle I,J,K\rangle=\sum_{r\in[R]}f_r(\bm{A})g_r(\bm{B})h_r(\bm{C}),
\]
where $f_r$, $g_r$, and $h_r$ are linear forms with coefficients in a field $\F$.
Such a decomposition computes $\bm{A}\bm{B}$ from the $R$ products
$f_r(\bm{A})g_r(\bm{B})$, combined according to the coefficients of $c_{ki}$
in the forms $h_r$. Hence the tensor rank $\Rk_\F(\langle I,J,K\rangle)$ over
$\F$ is the bilinear rank from the introduction.

\paragraph{Tensor Products.}
Pairing the row, inner, and column indices as $(i,i')$, $(j,j')$, and
$(k,k')$, respectively, gives
\[
 \langle I,J,K\rangle\otimes\langle I',J',K'\rangle
 \simeq \langle II',JJ',KK'\rangle.
\]
Choosing a rank decomposition for each factor and tensoring all pairs of terms gives
\[
 \Rk_\F(\langle II',JJ',KK'\rangle)
 \le \Rk_\F(\langle I,J,K\rangle)\,\Rk_\F(\langle I',J',K'\rangle).
\]

\section{Sch\"onhage's Identity}
\label{sec:schonhage}

In this section, we review Sch\"onhage's identity \cite{DBLP:journals/siamcomp/Schonhage81},
the starting point for both Coppersmith's algorithm and ours.
Consider a $2\times3$ matrix and a
$3\times2$ matrix with the following zero patterns.
\[
 \bm{A}_0=\begin{pmatrix}a_{00}&a_{01}&a_{02}\\0&a_{11}&a_{12}\end{pmatrix},
 \qquad
 \bm{B}_0=\begin{pmatrix}b_{00}&b_{01}\\b_{10}&0\\b_{20}&0\end{pmatrix}.
\]
The entries in the allowed positions are independent variables.
The lower-right entry of $\bm{A}_0\bm{B}_0$ is zero, so we label the
other three entries with the auxiliary matrix
\[
 \bm{C}_0=\begin{pmatrix}c_{00}&c_{01}\\c_{10}&0\end{pmatrix}.
\]
Define the trilinear form
\begin{equation}
 \begin{aligned}
 T=\tr(\bm{A}_0\bm{B}_0\bm{C}_0)
 &=(a_{00}b_{00}+a_{01}b_{10}+a_{02}b_{20})c_{00}\\
 &\quad +(a_{11}b_{10}+a_{12}b_{20})c_{01}\\
 &\quad +a_{00}b_{01}c_{10}.
 \end{aligned}
 \label{eq:T}
\end{equation}
Computing $T$ term by term uses six bilinear products. With $x$ an auxiliary
variable, Sch\"onhage's identity expresses $T$ as the coefficient of $x^2$
in the following sum of five rank-one terms over $\F[x]$, for every field $\F$.
\begin{align}
 \widetilde{T}(x)={}&(a_{00}+x^2a_{01})(b_{10}+x^2b_{00})c_{00}\notag\\
 &+(a_{00}+x^2a_{02})b_{20}(c_{00}-xc_{10})\notag\\
 &+(a_{00}+x^2a_{11})(b_{10}-xb_{01})c_{01}\notag\\
 &+(a_{00}+x^2a_{12})(b_{20}+xb_{01})(c_{01}+xc_{10})\notag\\
 &-a_{00}(b_{10}+b_{20})(c_{00}+c_{01}).
 \label{eq:U}
\end{align}
The constant and linear terms in $x$ cancel, and collecting the
remaining terms gives
\begin{equation}
 \widetilde{T}(x)=x^2T+x^3H(x),
 \label{eq:identity}
\end{equation}
where $H(x)$ has degree at most one in $x$ and its coefficients are
trilinear forms.

In the $M$-fold tensor power ($M\ge1$), each free input entry is an
independent variable indexed by a pair of length-$M$ vectors.
Since all factors use the same $x$,
degree $2M$ arises only by choosing $x^2T$ from each copy of \eqref{eq:identity}. Thus
\begin{equation}
 \widetilde{T}(x)^{\otimes M}=x^{2M}T^{\otimes M}+x^{2M+1}H_M(x),
 \label{eq:tensor-identity}
\end{equation}
where $H_M(x)$ is a polynomial in $x$ whose coefficients are trilinear forms. The five-term formula
\eqref{eq:U} has degree four, so its tensor power has degree at most
$4M$ and expands into $5^M$ rank-one terms over $\F[x]$.

\section{Coppersmith's Algorithm}
\label{sec:coppersmith}

In this section, we review Coppersmith's construction \cite{DBLP:journals/siamcomp/Coppersmith82}.
We highlight the steps that introduce the two logarithmic factors and the
field-size restriction so that the corresponding changes in our algorithm (Section~\ref{sec:our-algorithm}) are
easier to follow. Readers new to the construction
may wish to begin with Williams's exposition \cite[full version, Appendix~A]{DBLP:conf/stoc/Williams14}.

\subsection{Restricting the Inner Index}
\label{sec:classical-restriction}

Let $T$ be the trilinear form in \eqref{eq:T} and $\widetilde{T}(x)$ the
five-term formula in \eqref{eq:U}. For $M\ge1$, the sparse input matrices
$\bm{A}=(a_{\bm{i},\bm{j}})$ and $\bm{B}=(b_{\bm{j},\bm{k}})$ of $T^{\otimes M}$
have dimensions $2^M\times3^M$ and $3^M\times2^M$, respectively. Their outer indices are $\bm{i},\bm{k}\in[2]^M$, and
their common inner index is $\bm{j}\in[3]^M$.
For $s\in[M]$, we write $i_s$, $j_s$, and $k_s$ for the $s$-th coordinates
of $\bm{i}$, $\bm{j}$, and $\bm{k}$, respectively.

Coppersmith uses $\bm{A}\bm{B}$ to compute a dense product $\bm{X}\bm{Y}$,
where $\bm{X}\in\F^{I\times J}$ and $\bm{Y}\in\F^{J\times K}$.
He assigns each $j\in[J]$ to a distinct sparse index $\bm{j}$.
Column $\bm{j}$ of $\bm{A}$ encodes the $I$ entries in column $j$ of
$\bm{X}$, and row $\bm{j}$ of $\bm{B}$ encodes the $K$ entries in row
$j$ of $\bm{Y}$.

The zero patterns of $\bm{A}_0$ and $\bm{B}_0$ determine the allowed
positions in column $\bm{j}$ of $\bm{A}$ and row $\bm{j}$ of $\bm{B}$
coordinate by coordinate. When $j_s=0$, $i_s$ is fixed at $0$ and $k_s$ is free
to take either value in $\{0,1\}$. When $j_s\in\{1,2\}$, $i_s$ is free and
$k_s$ is fixed at $0$. Thus, for every inner index $\bm{j}$ of weight $m$,
exactly $m$ coordinates of $\bm{i}$ and $M-m$ coordinates of $\bm{k}$ are free.

For an integer $0\le m\le M$, define the restriction $\restr_m$ by setting
$a_{\bm{i},\bm{j}}$ and $b_{\bm{j},\bm{k}}$ to zero whenever $\wt(\bm{j})\ne m$.
Applying $\restr_m$ to \eqref{eq:tensor-identity} gives, over every field $\F$,
\[
 \restr_m\bigl(\widetilde{T}(x)^{\otimes M}\bigr)
 =x^{2M}\restr_m\bigl(T^{\otimes M}\bigr)
  +x^{2M+1}\restr_m\bigl(H_M(x)\bigr).
\]
The coefficient of $x^{2M}$ contains the term
$(\bm{A}\bm{B})_{\bm{i},\bm{k}}\cdot c_{\bm{k},\bm{i}}$ for every potentially
nonzero entry of the restricted product.
The formula on the left has
degree at most $4M$ and uses at most $5^M$ rank-one terms over $\F[x]$.

The number of retained inner indices is
\begin{equation}
 J=\binom Mm2^m.
 \label{eq:classical-indices}
\end{equation}
For each such $\bm{j}$, the free coordinates of $\bm{i}$ and $\bm{k}$ give
$2^m$ free entries in column $\bm{j}$ of $\bm{A}$ and $2^{M-m}$ in row
$\bm{j}$ of $\bm{B}$.

\subsection{Extracting a Dense Product over a Large Field}
\label{sec:classical-dense}

Omitting the discarded columns of $\bm{A}$ and the matching rows of
$\bm{B}$ leaves sparse matrices of sizes $2^M\times J$ and $J\times2^M$,
with $J$ as in \eqref{eq:classical-indices}. Coppersmith \cite{DBLP:journals/siamcomp/Coppersmith82}
uses all the positions counted in Section~\ref{sec:classical-restriction}
to encode the dense product $\langle I,J,K\rangle$, with $I=2^m$ and $K=2^{M-m}$.

Let $\bm{X}\in\F^{I\times J}$ and $\bm{Y}\in\F^{J\times K}$ be the dense
inputs. We seek fixed linear maps that encode $\bm{X}$ in $\bm{A}$ column by column
and $\bm{Y}$ in $\bm{B}$ row by row, so that $\bm{X}=\bm{A}'\bm{A}$
and $\bm{Y}=\bm{B}\bm{B}'$ for fixed matrices $\bm{A}'$ and $\bm{B}'$.
Since $\bm{X}\bm{Y}=\bm{A}'(\bm{A}\bm{B})\bm{B}'$, the dense output is
also a fixed linear function of the sparse output. Because all these maps are
linear, the rank of the dense product is at most that of the sparse product.

Such encodings exist whenever, for each $j\in[J]$, the columns of $\bm{A}'$
indexed by the \emph{support} $\mathcal I_j$ of column $j$ of $\bm{A}$, the
set of its free positions, contain an invertible $I\times I$ submatrix
$\bm{V}_j$. Indeed, we can put $\bm{V}_j^{-1}$ times column $j$ of $\bm{X}$ in the
entries of column $j$ of $\bm{A}$ that correspond to the columns of
$\bm{V}_j$, with zeros elsewhere.
The same condition on the rows of $\bm{B}'$ indexed by the support of each
row of $\bm{B}$ gives the encoding of $\bm{Y}$.

Coppersmith \cite{DBLP:journals/siamcomp/Coppersmith82} takes
$\bm{A}'\in\F^{I\times2^M}$ and $(\bm{B}')^{\mathsf T}\in\F^{K\times2^M}$ to
be rectangular Vandermonde matrices, in which any
$I$ columns of $\bm{A}'$, and any $K$ rows of $\bm{B}'$, form an invertible
matrix. Since every support of $\bm{A}$ has exactly $I$ positions and every
support of $\bm{B}$ has exactly $K$, this meets the condition. This choice
requires $\F$ to have at least $2^M$ elements.

\subsection{The \texorpdfstring{$O(N^2\log^2 N)$}{O(N² log² N)} Rank Bound}
\label{sec:classical-rank}

To turn the polynomial encoding of $\langle I,J,K\rangle$
(Section~\ref{sec:classical-dense}) into a rank bound, Coppersmith
first symmetrizes it to make the first input square and
then uses interpolation to recover the product.

\begin{theorem}[Coppersmith \cite{DBLP:journals/siamcomp/Coppersmith82}]\label{thm:classical}
Let $\alpha_0=2/(5\log 5)$. For every integer $N\ge2$ and every
field $\F$ with $|\F|\ge N$,
\[
 \Rk_\F\bigl(\langle N,N,\lfloor N^{\alpha_0}\rfloor\rangle\bigr)
 =O(N^2\log^2 N).
\]
\end{theorem}

\begin{proof}
Fix a positive integer $M$. For an integer $0\le m\le M$, apply
the inner-index restriction $\restr_m$ (Section~\ref{sec:classical-restriction})
to Sch\"onhage's tensor power $\widetilde{T}(x)^{\otimes M}$ in
\eqref{eq:tensor-identity}. The $x^{2M}$ coefficient of the restricted
formula encodes the product of the sparse inputs $\bm{A}$ and $\bm{B}$.
When $|\F|\ge 2^M$, we can use the Vandermonde construction
(Section~\ref{sec:classical-dense}) to encode the dense inputs
$\bm{X}\in\F^{I\times J}$ and $\bm{Y}\in\F^{J\times K}$.
The resulting formula still has degree at most $4M$ and at most $5^M$
rank-one terms. Coppersmith chooses $m\approx4M/5$ to maximize
$N_0=IJ=\binom Mm4^m$, the number of entries in the first dense input $\bm{X}$.
For $m=\lfloor4M/5\rfloor$, Stirling's formula gives $N_0=\Theta(5^M/\sqrt M)$.

Let $\bm{Z}\in\F^{K\times I}$ label the entries of $\bm{X}\bm{Y}$.
The trace identity
$\tr(\bm{X}\bm{Y}\bm{Z})=\tr(\bm{X}^{\mathsf T}\bm{Z}^{\mathsf T}\bm{Y}^{\mathsf T})$
gives a second encoding with $I$ and $J$ interchanged. Tensoring the two
encodings gives
\[
 \langle I,J,K\rangle\otimes\langle J,I,K\rangle
 \simeq\langle N_0,N_0,K^2\rangle.
\]
Both encodings start in degree $2M$, so using the same $x$ in both factors
gives $\langle N_0,N_0,K^2\rangle$ as the coefficient of $x^{4M}$.
The degree is at most $8M$. If $\F$ has at least $8M+1$ elements,
we can recover this coefficient by evaluating at that many distinct points
and interpolating. Each evaluation has at most $5^{2M}$ rank-one terms, and
interpolation is linear. Thus
\begin{equation}
 \Rk_\F(\langle N_0,N_0,K^2\rangle)
 \le (8M+1)5^{2M}=O(N_0^2 M^2).\mbox{\footnotemark}
 \label{eq:classical-interpolation}
\end{equation}
\footnotetext{One factor of order $M$ in \eqref{eq:classical-interpolation}
comes from the $8M+1$ interpolation points and the other from squaring
the term bound $5^M=\Theta(N_0\sqrt M)$ under symmetrization.}

Since $M-m\ge M/5$ and $N_0=\binom Mm4^m\le 5^M$, the width satisfies
$K^2=4^{M-m}\ge(5^M)^{\alpha_0}\ge N_0^{\alpha_0}$.
Take $M$ to be the first positive integer with $N_0\ge N$.
Increasing $M$ by one changes $N_0=\Theta(5^M/\sqrt M)$ by at most a
constant factor, so $N_0=\Theta(N)$ and $M=\Theta(\log N)$.
For large $N$, both $2^M$ and $8M+1$ are at most $N\le|\F|$.
Zero-padding the inputs to sizes $N_0\times N_0$ and $N_0\times K^2$ then
gives rank $O(N^2\log^2 N)$ by \eqref{eq:classical-interpolation}.
\end{proof}

\section{Our Algorithm}
\label{sec:our-algorithm}

In this section, we present our algorithm for attaining the optimal quadratic
rank bound of Theorem~\ref{thm:main}. We largely follow Coppersmith's
construction (Section~\ref{sec:coppersmith}), starting from tensor powers
of Sch\"onhage's identity (Section~\ref{sec:schonhage}).
To remove Coppersmith's two logarithmic factors, we fix both the inner and
column weights to avoid interpolation (Section~\ref{sec:exact}) and choose
the inner weight just above $4M/5$ to control the number of surviving terms
(Section~\ref{sec:our-rank}).
To extend the construction to any field, we also replace the Vandermonde
matrices used for dense extraction with $\{0,1\}$-matrices (Section~\ref{sec:extract}).

\subsection{Restricting the Inner and Column Indices}
\label{sec:exact}

A surprisingly simple restriction leaves only the degree-$2M$ term in
\eqref{eq:tensor-identity}: once the inner weight is fixed, we also restrict
the column index $\bm{k}$ to a single Hamming weight. Evaluating at $x=1$ then gives the restricted
product directly. Even after this restriction on $\bm{k}$, the quadratic
rank bound of Theorem~\ref{thm:main} holds for a dense product of width
$\lfloor N^\alpha\rfloor$ for every fixed exponent $0\le\alpha<\alpha_0$
(Section~\ref{sec:our-rank}).

\begin{lemma}\label{lem:exact}
Fix integers $M\ge1$ and $0\le m,w\le M$.
Let $T$ be the trilinear form in \eqref{eq:T} and $\widetilde{T}(x)$ the five-term
formula in \eqref{eq:U}. Define the restriction $\restr_{m,w}$ on the
tensor-power variables by the following two rules.
\begin{itemize}
 \item If $\wt(\bm{j})\ne m$, set $a_{\bm{i},\bm{j}}$ and
 $b_{\bm{j},\bm{k}}$ to zero.
 \item If $\wt(\bm{k})\ne w$, set $b_{\bm{j},\bm{k}}$ and
 $c_{\bm{k},\bm{i}}$ to zero.
\end{itemize}
Over every field $\F$,
\[
 \restr_{m,w}\bigl(\widetilde{T}(x)^{\otimes M}\bigr)
       =x^{2M}\restr_{m,w}\bigl(T^{\otimes M}\bigr).
\]
Furthermore, among the $5^M$ terms obtained by tensoring \eqref{eq:U}
to form $\widetilde{T}(x)^{\otimes M}$, at most $W_{\ge m}$ remain nonzero after
applying $\restr_{m,w}$, where
\[
 W_{\ge m}=\sum_{\ell=m}^M W_\ell,\qquad
 W_\ell=\binom{M}{\ell}4^\ell.
\]
\end{lemma}

\begin{proof}
Consider a monomial in the expansion of $\restr_{m,w}(\widetilde{T}(x)^{\otimes M})$.
By \eqref{eq:identity}, each of its $M$ factors comes from $x^2T$
or $x^3H(x)$. Expanding \eqref{eq:U} gives
\[
 H(x)=
 \underbrace{(a_{12}-a_{02})b_{20}c_{10}}_{\text{group 1}}
 +\underbrace{(a_{12}-a_{11})b_{01}c_{01}
       +x\bigl(a_{01}b_{00}c_{00}+a_{12}b_{01}c_{10}\bigr)}_{\text{group 2}}.
\]
Compare the $j$-indices in $\bm{A}$ and $\bm{B}$ one coordinate at a time.
They agree in every factor from $T$ or
group 1, while in a factor from group 2 only the index in $\bm{A}$ is
nonzero. The difference between the two
Hamming weights therefore counts the factors from group 2. Since the
restriction fixes both weights at $m$, no such factor survives.

With group 2 excluded, the $k$-indices in $\bm{B}$ and $\bm{C}$ agree in every
factor from $T$, while each factor from group 1 pairs $b_{20}$ ($k=0$)
with $c_{10}$ ($k=1$). Both indices have weight
$w$ after restriction, so group 1 is also excluded. Since only $x^2T$
can contribute in each factor,
\[
 \restr_{m,w}\bigl(\widetilde{T}(x)^{\otimes M}\bigr)
 =\restr_{m,w}\bigl((x^2T)^{\otimes M}\bigr)
 =x^{2M}\restr_{m,w}\bigl(T^{\otimes M}\bigr).
\]

For the term count, return to the five summands in \eqref{eq:U}.
Choosing the fifth summand in coordinate $s$ forces $j_s=0$
in the $\bm{A}$ factor. Since $\wt(\bm{j})=m$, a surviving term must use one
of the first four summands in at least $m$ coordinates. There are
$\binom{M}{\ell}4^\ell$ choices with exactly $\ell$ such coordinates,
so summing over $\ell\ge m$ gives the upper bound $W_{\ge m}$.
\end{proof}

\subsection{Extracting a Dense Product over Any Field}
\label{sec:extract}

The Vandermonde matrices of Section~\ref{sec:classical-dense} require $2^M$
distinct field elements. To meet the same condition over any field, we allow
each support $\log J$ more positions than the $I$ entries it encodes. This
slack lets us build a $\{0,1\}$-matrix $\bm A'$ one row at a time, choosing
the bits of each new row deterministically so that adding the row increases
the rank on every support.

\begin{lemma}\label{lem:dense}
Let $\F$ be a field of characteristic $p$, and let
$\mathcal I_0,\ldots,\mathcal I_{J-1}\subseteq[\widehat I]$ each have at least
$I+\log J$ elements. Then there is a $\{0,1\}$-matrix
$\bm A'\in\F^{I\times\widehat I}$ such that, for every $j\in[J]$, the columns
of $\bm A'$ indexed by $\mathcal I_j$ contain an invertible $I\times I$
submatrix. It can be constructed deterministically over the prime
subfield in $\poly(\widehat I,J,\log(2+p))$ bit operations.
\end{lemma}

\begin{proof}
Suppose that for every $j\in[J]$, the first $r<I$ rows of $\bm A'$ restricted
to the columns in $\mathcal I_j$ have rank $r$. We seek a new binary row that
raises all $J$ ranks. Within each $\mathcal I_j$, read the columns of the
first $r$ rows from left to right. Mark a column if it lies outside the span
of the preceding columns. For the new row to stay in the row span on
$\mathcal I_j$, its bit at each of the $|\mathcal I_j|-r$ unmarked columns must
equal a fixed linear combination of earlier marked bits. At each unmarked
column, use the value of this linear combination as the reference bit if it
is $0$ or $1$, and use $0$ otherwise. Any row that stays in the span on
$\mathcal I_j$ must agree with the reference bit at every unmarked column.

Let $Z$ count the sets $\mathcal I_j$ on which the new row agrees with the
reference bit at every unmarked column. Every set on which the rank fails to increase
is counted by $Z$, so it suffices to find a row with $Z=0$. For a
uniformly random binary row, each reference bit is determined by earlier
bits, so $\mathbb E[Z]=\sum_{j\in[J]}2^{r-|\mathcal I_j|}\le 1/2$ by
$|\mathcal I_j|-r\ge 1+\log J$, and some row has $Z=0$. To find one
deterministically, we use the method of conditional expectations
\cite[Section~3.4]{DBLP:journals/fttcs/Vadhan12}, fixing the bits one at a
time while keeping $\mathbb E[Z]\le 1/2$. This is possible because, given any
prefix, a set $\mathcal I_j$ contributes $0$ to $\mathbb E[Z]$ if a fixed bit
at an unmarked column already differs from its reference bit, and
$2^{-h_j}$ otherwise, where $h_j$ is the number of unfixed unmarked columns
in $\mathcal I_j$. Repeating this for $r=0,\ldots,I-1$ gives rank $I$ on
every $\mathcal I_j$.

Scaled by $2^{\widehat I}$, these conditional expectations are integers with
$O(\widehat I+\log J)$ bits, so we can compare them exactly. Computing the linear combinations that define
the reference bits requires solving systems with binary coefficient matrices
whose number and dimensions are polynomial in $\widehat I$ and $J$.
Fraction-free elimination with Hadamard's determinant inequality over
$\mathbb Q$, or elimination modulo $p$ in positive characteristic, gives
the stated bit complexity.
\end{proof}

\subsection{The \texorpdfstring{$O_\alpha(N^2)$}{O\_α(N²)} Rank Bound}
\label{sec:our-rank}

{\renewcommand{\mainranktitlesuffix}{, restated}\mainranktheorem*}

\begin{proof}
Restricting the second input to one column gives the $N^2$ lower bound.

\proofpart{Rank Bound for Fixed Weights}
Fix integers $1\le m\le M$ and $0\le w\le M-m$. As in
Section~\ref{sec:classical-restriction}, the tensor power $T^{\otimes M}$ of
the trilinear form in \eqref{eq:T} represents the product of two sparse
matrices $\bm A$ and $\bm B$ whose zero patterns are inherited coordinatewise
from $\bm A_0$ and $\bm B_0$. In the restricted tensor
$\restr_{m,w}(T^{\otimes M})$ of Lemma~\ref{lem:exact}, the inner indices
$\bm j$ have weight $m$ and the column indices $\bm k$ have weight $w$.
On these indices, $\bm A$ and $\bm B$ have sizes $\widehat I\times J$ and
$J\times\widehat K$, respectively, where $\widehat I=2^M$, $J=\binom Mm2^m$, and
$\widehat K=\binom Mw$.
Each retained column of $\bm A$ has $2^m$ free entries, and the matching row
of $\bm B$ has $\binom{M-m}{w}$, since the ones of $\bm k$ lie among the
zeros of $\bm j$.
By Lemma~\ref{lem:exact}, evaluating the restricted encoding
$\restr_{m,w}(\widetilde T(x)^{\otimes M})$ at $x=1$ gives a formula for
$\bm A\bm B$ with at most $W_{\ge m}$ terms.
Applying Lemma~\ref{lem:dense} to the supports of the columns of $\bm A$ and
of the rows of $\bm B$ gives the matrices $\bm A'$ and $(\bm B')^{\mathsf T}$
of Section~\ref{sec:classical-dense}, and hence extracts
$\langle I,J,K\rangle$, whenever
\begin{equation}
 I+\log J\le 2^m,\qquad K+\log J\le\binom{M-m}{w}.
 \label{eq:our-support-sizes}
\end{equation}
Symmetrizing as in Section~\ref{sec:classical-rank} gives
\[
 S=IJ,\qquad \Rk_\F(\langle S,S,K^2\rangle)\le W_{\ge m}^2.
\]

\proofpart{Parameter Selection}
We choose $m$, $w$, $I$, and $K$ as functions of $M$ so that
\eqref{eq:our-support-sizes}, $W_{\ge m}=O_\alpha(S)$, and $K^2\ge S^\alpha$
hold for all sufficiently large $M$, then choose $M$ so that $N\le S=O_\alpha(N)$.
Fix a rational $\rho$ with $4/5<\rho<1-\alpha/(5\alpha_0)$, which is possible
since $\alpha<\alpha_0$. Let $m=\lceil\rho M\rceil$, and choose
$w=\lfloor(M-m)/2\rfloor$ to maximize the number of free entries in each
retained row of $\bm B$. Take $I=2^{m-1}$ and
$K=\bigl\lfloor\tfrac12\binom{M-m}{w}\bigr\rfloor$.
Both free-entry counts grow exponentially in $M$, so taking half leaves at least
the $\log J=O(M)$ extra positions required by \eqref{eq:our-support-sizes}
for all sufficiently large $M$. With this choice, $S=IJ=W_m/2$.
For $m\le r<M$, since $m\ge\rho M$,
\[
 \frac{W_{r+1}}{W_r}=\frac{4(M-r)}{r+1}\le\frac{4(1-\rho)}{\rho}<1,
\]
so summing the geometric bound gives $W_{\ge m}=O_\alpha(S)$.

For the width, the central binomial coefficient $\binom{M-m}{w}$ is at least
the average $2^{M-m}/(M-m+1)$. Thus $\log(K^2)\ge 2(1-\rho)M-O(\log M)$,
while $S\le 5^M$ gives $\log(S^\alpha)\le (\alpha\log 5)M$.
Since $2(1-\rho)>2\alpha/(5\alpha_0)=\alpha\log 5$, the gap between the linear terms eventually
exceeds the $O(\log M)$ loss, giving the required width $K^2\ge S^\alpha$.

For all sufficiently large $M$, both \eqref{eq:our-support-sizes} and
$K^2\ge S^\alpha$ hold. Starting there, take the first $M$ for which $S\ge N$.
The initial value of $S=\binom Mm4^m/2$ depends only on $\alpha$.
Increasing $M$ by one increases $m$ by at most one, so it multiplies $S$ by
$(M+1)/(M+1-m)$ or $4(M+1)/(m+1)$, both $O_\alpha(1)$. Hence $S=O_\alpha(N)$.
Since $S\ge4^{\rho M}/2$, the search reaches $M=O_\alpha(\log N)$ using
$O_\alpha(\log N)$-bit integers. Zero-padding now gives the desired rank
bound $W_{\ge m}^2=O_\alpha(N^2)$.

\proofpart{Construction Time}
Since $M=O_\alpha(\log N)$, Lemma~\ref{lem:dense} constructs $\bm A'$ and
$(\bm B')^{\mathsf T}$ in $\poly_\alpha(N,\log(2+p))$ bit operations.
Elimination over the prime subfield then finds an invertible $I\times I$ or
$K\times K$ submatrix in each support and inverts it, which gives the
encoding maps within the same bound. The tensor power has only
$5^M=\poly_\alpha(N)$ terms, so applying these maps to the surviving terms
at $x=1$ and symmetrizing takes $\poly_\alpha(N)$ field operations.

When $p=0$, the encoding coefficients are entries of inverses of binary
matrices of size $\poly_\alpha(N)$, so by Cramer's rule and Hadamard's
inequality they are rationals with $\poly_\alpha(N)$ bits. The remaining
matrix and tensor products therefore take $\poly_\alpha(N)$ bit operations.
When $p>0$, each operation in $\mathbb F_p$ costs $\poly(\log(2+p))$ bit
operations, giving the stated bound.
\end{proof}

\bibliographystyle{alphaurl}
\bibliography{references}

\begin{thebibliography}{{Ope}26b}

\bibitem[AvdBZ26]{DBLP:journals/corr/abs-2610-30054}
Alimzhan Amanov, Maxim van~den Berg, and Jeroen Zuiddam.
\newblock Multiplying matrices via polynomials: exposition and barriers.
\newblock {\em CoRR}, abs/2610.30054, 2026.
\newblock \href {https://arxiv.org/abs/2610.30054} {\path{arXiv:2610.30054}}.

\bibitem[BD76]{DBLP:journals/siamcomp/BrockettD76}
Roger~W. Brockett and David~P. Dobkin.
\newblock On the number of multiplications required for matrix multiplication.
\newblock {\em {SIAM} J. Comput.}, 5(4):624--628, 1976.
\newblock \href {https://doi.org/10.1137/0205041} {\path{doi:10.1137/0205041}}.

\bibitem[Cop82]{DBLP:journals/siamcomp/Coppersmith82}
Don Coppersmith.
\newblock Rapid multiplication of rectangular matrices.
\newblock {\em {SIAM} J. Comput.}, 11(3):467--471, 1982.
\newblock \href {https://doi.org/10.1137/0211037} {\path{doi:10.1137/0211037}}.

\bibitem[Cop97]{DBLP:journals/jc/Coppersmith97}
Don Coppersmith.
\newblock Rectangular matrix multiplication revisited.
\newblock {\em J. Complex.}, 13(1):42--49, 1997.
\newblock \href {https://doi.org/10.1006/JCOM.1997.0438}
  {\path{doi:10.1006/JCOM.1997.0438}}.

\bibitem[Gal12]{DBLP:conf/focs/Gall12}
Fran{\c{c}}ois~Le Gall.
\newblock Faster algorithms for rectangular matrix multiplication.
\newblock In {\em 53rd Annual {IEEE} Symposium on Foundations of Computer
  Science, {FOCS} 2012, New Brunswick, NJ, USA, October 20-23, 2012}, pages
  514--523. {IEEE} Computer Society, 2012.
\newblock \href {https://doi.org/10.1109/FOCS.2012.80}
  {\path{doi:10.1109/FOCS.2012.80}}.

\bibitem[GU18]{DBLP:conf/soda/GallU18}
Francois~Le Gall and Florent Urrutia.
\newblock Improved rectangular matrix multiplication using powers of the
  coppersmith-winograd tensor.
\newblock In Artur Czumaj, editor, {\em Proceedings of the Twenty-Ninth Annual
  {ACM-SIAM} Symposium on Discrete Algorithms, {SODA} 2018, New Orleans, LA,
  USA, January 7-10, 2018}, pages 1029--1046. {SIAM}, 2018.
\newblock \href {https://doi.org/10.1137/1.9781611975031.67}
  {\path{doi:10.1137/1.9781611975031.67}}.

\bibitem[{Ope}26a]{OAI:Complex-Matrix-Multiplication-Below-2.258-and-Rectangular-Bounds-September-24-2026}
{OpenAI}.
\newblock {Complex Matrix Multiplication Below $2.258$ and Rectangular Bounds}.
\newblock OpenAI Math Release preprint
  \href{https://github.com/openai/math/blob/main/preprints/Complex-Matrix-Multiplication-Below-2.258-and-Rectangular-Bounds-September-24-2026/Complex-Matrix-Multiplication-Below-2.258-and-Rectangular-Bounds-September-24-2026.pdf}{OAI:Complex-Matrix-Multiplication-Below-2.258-and-Rectangular-Bounds-September-24-2026},
  2026.

\bibitem[{Ope}26b]{OAI:The-matrix-multiplication-exponent-is-nine-fourths-November-24-2026}
{OpenAI}.
\newblock {The matrix multiplication exponent is nine fourths}.
\newblock OpenAI Math Release preprint
  \href{https://github.com/openai/math/blob/main/preprints/The-matrix-multiplication-exponent-is-nine-fourths-November-24-2026/paper.pdf}{OAI:The-matrix-multiplication-exponent-is-nine-fourths-November-24-2026},
  2026.

\bibitem[Sch81]{DBLP:journals/siamcomp/Schonhage81}
Arnold Sch{\"{o}}nhage.
\newblock Partial and total matrix multiplication.
\newblock {\em {SIAM} J. Comput.}, 10(3):434--455, 1981.
\newblock \href {https://doi.org/10.1137/0210032} {\path{doi:10.1137/0210032}}.

\bibitem[Uzn26]{DBLP:journals/corr/abs-2610-10494}
Przemyslaw Uznanski.
\newblock Rectangular matrix multiplication from polynomial products.
\newblock {\em CoRR}, abs/2610.10494, 2026.
\newblock \href {https://arxiv.org/abs/2610.10494} {\path{arXiv:2610.10494}}.

\bibitem[Vad12]{DBLP:journals/fttcs/Vadhan12}
Salil~P. Vadhan.
\newblock Pseudorandomness.
\newblock {\em Found. Trends Theor. Comput. Sci.}, 7(1-3):1--336, 2012.
\newblock \href {https://doi.org/10.1561/0400000010}
  {\path{doi:10.1561/0400000010}}.

\bibitem[VW26]{vw26}
Virginia Vassilevska~Williams.
\newblock The exponents for rectangular matrix multiplication are also tight,
  2026.
\newblock URL: \url{https://people.csail.mit.edu/virgi/rectangularmultopt.pdf}.

\bibitem[VXXZ24]{DBLP:conf/soda/WilliamsXXZ24}
Virginia {Vassilevska Williams}, Yinzhan Xu, Zixuan Xu, and Renfei Zhou.
\newblock New bounds for matrix multiplication: from alpha to omega.
\newblock In David~P. Woodruff, editor, {\em Proceedings of the 2024 {ACM-SIAM}
  Symposium on Discrete Algorithms, {SODA} 2024, Alexandria, VA, USA, January
  7-10, 2024}, pages 3792--3835. {SIAM}, 2024.
\newblock \href {https://doi.org/10.1137/1.9781611977912.134}
  {\path{doi:10.1137/1.9781611977912.134}}.

\bibitem[Wil14]{DBLP:conf/stoc/Williams14}
Ryan Williams.
\newblock New algorithms and lower bounds for circuits with linear threshold
  gates.
\newblock In David~B. Shmoys, editor, {\em Symposium on Theory of Computing,
  {STOC} 2014, New York, NY, USA, May 31 - June 03, 2014}, pages 194--202.
  {ACM}, 2014.
\newblock See Appendix A of the full version for an exposition of
  {Coppersmith}'s algorithm.
\newblock \href {https://arxiv.org/abs/1401.2444} {\path{arXiv:1401.2444}},
  \href {https://doi.org/10.1145/2591796.2591858}
  {\path{doi:10.1145/2591796.2591858}}.

\end{thebibliography}

\end{document}